\documentclass[11pt, letterpaper]{article}

\usepackage[T1]{fontenc}
\usepackage{lmodern}
\usepackage{amsmath, amssymb, amsthm, dsfont, mathtools}
\usepackage{xspace}
\usepackage{graphicx}
\usepackage{tikz}
\usepackage{nicefrac}
\usepackage{aligned-overset}
\usepackage[dvipsnames]{xcolor}
\usepackage{url}
\usepackage[ruled,vlined, linesnumbered]{algorithm2e}
\usepackage{enumitem}
\usepackage{float}

\usepackage[top=1in, bottom=1in, left=1in, right=1in]{geometry}
\usepackage{comment}
\usetikzlibrary{calc}
\usetikzlibrary{arrows.meta}

\definecolor{lightgreen}{RGB}{111,205,106}

\theoremstyle{definition}
\newtheorem{definition}{Definition}

\theoremstyle{plain}
\newtheorem{theorem}[definition]{Theorem}

\newtheorem{lemma}[definition]{Lemma}

\newtheorem{observation}[definition]{Observation}

\usepackage{thm-restate}

\usepackage{hyperref}
\usepackage[nameinlink]{cleveref}

\hypersetup{
  colorlinks=true,
  linkcolor=Violet,
  citecolor=Violet,
  urlcolor=Violet
}

\crefformat{lemma}{#2Lemma~#1#3}
\crefformat{theorem}{#2Theorem~#1#3}
\crefformat{proposition}{#2Proposition~#1#3}
\crefformat{remark}{#2Remark~#1#3}
\crefformat{equation}{#2(#1)#3}
\crefformat{corollary}{#2Corollary~#1#3}
\crefformat{example}{#2Example~#1#3}
\crefformat{definition}{#2Definition~#1#3}
\crefformat{figure}{#2Figure~#1#3}
\crefformat{observation}{#2Observation~#1#3}
\crefformat{claim}{#2Claim~#1#3}
\crefformat{section}{#2Section~#1#3}
\crefformat{question}{#2Question~#1#3}
\crefformat{algorithm}{#2Algorithm~#1#3}

\newcommand{\opt}{\mathrm{OPT}}
\newcommand{\alg}{\ensuremath{\textsc{Alg}}\xspace}
\newcommand{\bigO}{\mathcal{O}}

\newcommand{\Z}{\mathbb{Z}}
\newcommand{\R}{\mathbb{R}}
\newcommand{\mst}{\mathrm{MST}}

\newcommand{\visited}{\ensuremath{V^*}\xspace}
\newcommand{\organize}{\ensuremath{\textsc{OrganizeClusters}}\xspace}
\newcommand{\traverse}{\ensuremath{\textsc{Traverse}}\xspace}

\usepackage{todonotes}
\title{Constant-competitive online graph exploration}
\author{Júlia Baligács \qquad Christian Coester \qquad  Marek Zbysiński\\[1em] University of Oxford}
\date{}

\begin{document}

\maketitle

\begin{abstract}
In the online graph exploration problem, an agent must visit every vertex of an initially unknown undirected graph with nonnegative edge weights while minimizing the total distance traveled.
Upon first visiting a vertex, the agent learns its neighbors and the weights of the corresponding edges.
Kalyanasundaram and Pruhs introduced this model in 1994 and asked whether it admits a constant-competitive algorithm on general graphs.
Despite extensive research, constant competitive ratios were known only under additional assumptions, such as excluding a fixed minor or bounding the number of distinct edge weights.
On general graphs with $n$ vertices, the $\mathcal{O}(\log n)$ guarantee achieved by the greedy nearest-neighbor algorithm stood for decades before it was recently improved to $\mathcal{O}(\log n/\log\log n)$.

We finally resolve the question of Kalyanasundaram and Pruhs by giving a deterministic constant-competitive algorithm for general graphs.
\end{abstract}

\section{Introduction}

Navigating and exploring networks are fundamental and extensively studied tasks in graph algorithms, with applications ranging from logistics to information retrieval. In many real-world settings, such as mapping uncharted terrain or searching a linked data set, we face the additional challenge that the structure of the network is initially unknown. The online graph exploration problem models such settings, capturing the challenge of planning an efficient traversal while still discovering the network itself.

More precisely, in the online graph exploration problem, introduced by Kalyanasundaram and Pruhs~\cite{Kalyanasundaram94}, a single agent must visit every vertex of an initially unknown, connected, and undirected graph $G=(V,E,w)$ with nonnegative edge weights given by $w\colon E\to\R_{\geq 0}$.
The agent begins at a designated \emph{starting vertex} $s\in V$ and must return to~$s$ after visiting all vertices.
Upon first visiting a vertex, the agent learns the unique identifiers of its neighbors and the weights of the corresponding edges.
The objective is to minimize the total distance traveled, which we also call the \emph{total cost}.

The offline version of the problem corresponds to the metric traveling salesperson problem~(TSP), where we seek a shortest closed walk in~$G$ that visits all vertices.
Note that the starting vertex is irrelevant here.
The problem is well known to be NP-hard~\cite{Rosenkrantz77}, and finding good polynomial-time approximation algorithms for TSP and its variants~\cite{PapadimitriouYannakakis93, GoemansWilliamson95, SvenssonTV18, Zenklusen19}, both on general graphs~\cite{Christofides76, KarlinKO21} and on restricted graph classes~\cite{Arora98, GrigniKP95, AroraGKKW98, DemaineHK11}, is one of the most extensively studied topics in combinatorial optimization.

We use \emph{competitive analysis} to measure the quality of an online graph exploration algorithm~$\alg$.
For a graph~$G$ and a starting vertex~$s\in V(G)$, let $\alg(G,s)$ denote the cost incurred by~$\alg$ and let $\opt(G)$ denote the offline optimum, that is, the length of a shortest TSP tour.
The algorithm~$\alg$ is \emph{$\rho$-competitive} if $\alg(G,s)\leq \rho\cdot\opt(G)$ for every such pair $(G,s)$.
The infimum over such~$\rho$ is the \emph{competitive ratio of $\alg$}.

In their 1994 paper introducing online graph exploration, Kalyanasundaram and Pruhs~\cite{Kalyanasundaram94} asked whether the problem admits a constant-competitive algorithm.
In other words, can we obtain a constant-factor approximation for TSP when the agent learns the graph only as it traverses it?
Despite extensive research, this question remained open for more than three decades.
Rosenkrantz, Stearns, and Lewis~\cite{Rosenkrantz77} studied the Nearest Neighbor algorithm as a greedy TSP heuristic well before online graph exploration was introduced, and their analysis yields a competitive ratio of $\Theta(\log n)$ on graphs with $n$ vertices.
This remained the best known asymptotic guarantee for general graphs until very recently, when Baligács~\cite{Baligacs2026Sublogarithmic} and Klimm~\cite{Klimm2026Sublogarithmic} independently improved it to~$\bigO(\log n/\log\log n)$.
The lower bound for deterministic algorithms was improved from~$5/2$~\cite{DobrevKM12} to $10/3$~\cite{BirxDHK21} and most recently to~$4$~\cite{Baligacs26}.
Constant competitive ratios were known for graphs with a bounded number of distinct edge weights~\cite{Megow2012} and for planar graphs~\cite{Kalyanasundaram94}.
The latter result was extended first to graphs of bounded genus~\cite{Megow2012} and then to every graph class excluding a fixed minor~\cite{BaligacsDHS26}.
For some more restricted graph classes, the optimal deterministic competitive ratio is known, as is the case for unweighted graphs and cycles~\cite{miyazaki}, and for tadpole graphs~\cite{TadpoleGraphs}, while for unicyclic graphs~\cite{Fritsch21,Unicyclic} and cactus graphs~\cite{Fritsch21} the gap between upper and lower bounds has been narrowed.

In this work, we finally resolve the question by Kalyanasundaram and Pruhs by proving the following.

\begin{theorem}\label{thm:mainthm}
    There is a constant-competitive algorithm for the online graph exploration problem.
\end{theorem}

\subsection{Further related work}

Let us give an overview of previous strategies for the online graph exploration problem.
As mentioned above, the greedy Nearest Neighbor heuristic has competitive ratio $\Theta(\log n)$ on graphs with~$n$ vertices~\cite{Rosenkrantz77}.
Interestingly, the $\Omega(\log n)$ lower bound already holds on unweighted planar graphs~\cite{HougardyW15} and on trees~\cite{Fritsch21}.
On unweighted graphs, depth-first search (DFS) is easily seen to be 2-competitive, and this ratio was proven to be optimal~\cite{miyazaki}.

The main idea behind \emph{hierarchical depth-first search (hDFS)} is to perform DFS at each level of a hierarchy of components. Each level corresponds to a different weight threshold and consists of the connected components of the input graph that remain after deleting all edges heavier than that threshold.
Megow, Mehlhorn, and Schweitzer~\cite{Megow2012} introduced hDFS and showed that it is constant-competitive on graphs with a bounded number of distinct edge weights and~$\bigO(\log n)$-competitive when edge weights are rounded to powers of two.
Recent refinements of hDFS \cite{Baligacs2026Sublogarithmic,Klimm2026Sublogarithmic} choose the thresholds depending on~$n$ and achieve a competitive ratio of $\bigO(\log n/\log\log n)$.
For both hDFS and its later refinement, a matching lower bound is known already on paths.

Kalyanasundaram and Pruhs~\cite{Kalyanasundaram94} introduced the algorithm ShortCut.
Megow, Mehlhorn, and Schweitzer~\cite{Megow2012} later clarified its definition and called their version \emph{Blocking}.
The main idea is to perform DFS while postponing traversal of an edge to an unexplored vertex whenever a lighter such edge is nearby, in which case the heavier edge is called \emph{blocked}.
Blocking achieves a constant competitive ratio on every graph class excluding a fixed minor~\cite{BaligacsDHS26}.
On general graphs, however, its competitive ratio has a lower bound in $n^{\Omega(1)}$ for every fixed positive value of the blocking parameter, even on graphs with only two distinct edge weights~\cite{Megow2012}.
Of the algorithms discussed above, Blocking is the one most closely related to ours, and we build on some of its key ideas.

Other work on online graph exploration has studied variants with predictions or advice~\cite{DobrevKM12,BockenhauerFU22,EberleLMNS22,Gehnen26}, as well as randomized algorithms~\cite{BaligacsHV26}.
Related settings include the exploration of directed graphs~\cite{FoersterW16,FleischerT05,DengPapadimitriou1999,AlbersHenzinger2000}, exploration by a team of agents~\cite{CossonMas26,dereniowski,FraigniaudGKP06,disserlower}, and traversing layered graphs~\cite{PapadimitriouY91,FiatFKRRV98,BubeckCR25,CoesterT26,BaiCC25}.

\subsection{Preliminaries}\label{sec:preliminaries}
In this subsection, we describe some assumptions and notation used throughout the paper that are standard in the study of the online graph exploration problem.

First, we assume throughout that all edge weights are non-zero and powers of two.
This assumption is without loss of generality for obtaining a constant competitive ratio:
If a graph does not fulfill these properties, whenever the algorithm reaches a new vertex, it runs DFS from that vertex using only zero-weight edges.
This search incurs no cost, and the algorithm then treats all vertices reached by the search as a single vertex.
Whenever the agent discovers an edge of non-zero weight, it rounds its weight up to the next power of two.
The algorithm's cost on the original graph is then upper bounded by its cost on the modified graph, while the offline optimum in the modified graph is at most twice that in the original graph.
Thus, the competitive ratio obtained on general graphs is at most twice the ratio obtained under this assumption.

Next, a vertex is \emph{explored} if it has been visited by the agent, and we let $\visited$ denote the set of explored vertices at the time under consideration.
Let $G[\visited]$ be the subgraph of the input graph $G$ induced by the explored vertices, and, for $u,v\in\visited$, let $d(u,v)$ denote the shortest-path distance in it.
Note that~$d(u,v)$ may decrease during the course of exploration, but never increase.
A \emph{boundary edge}~$e$ has one explored endpoint, denoted $x_e$, and one unexplored endpoint, denoted $y_e$.
If the agent traverses a boundary edge~$e$, we call it a \emph{discovery edge} and retain the notation $x_e$ and $y_e$ for its endpoints. For a set of edges $F\subseteq E$, we denote by $w(F)=\sum_{e\in F}w(e)$ their total weight.

Last, observe that traversing each edge of a minimum spanning tree twice gives a valid TSP tour. On the other hand, every TSP tour contains a spanning tree. Therefore, we have
\begin{equation}\label{eq:opt-mst-bound}
    w(\mst) \leq \opt(G) \leq 2\, w(\mst),
\end{equation}
where $\mst$ denotes an arbitrary minimum spanning tree of the input graph $G$.
This allows us to estimate an algorithm's cost by the weight of a minimum spanning tree instead of the offline optimum.

\subsection{High-level overview of the algorithm and its proof}

Our algorithm is a modification of the Blocking algorithm studied in~\cite{Kalyanasundaram94,Megow2012,BaligacsDHS26}.
As in Blocking, we repeatedly choose a nearby eligible boundary edge, traverse it, and explore recursively from the newly visited vertex before returning.
In Blocking, a boundary edge is blocked, and hence ineligible, whenever a lighter boundary edge is sufficiently close to it.
As observed in~\cite{Megow2012,BaligacsHV26}, the blocking condition directly implies that no short path of lighter edges connects the endpoints of a discovery edge in the final graph $G$.
For graph classes excluding a fixed minor, the authors of~\cite{BaligacsDHS26} use this `separation property' to bound the total weight of the discovery edges by a constant multiple of $\opt(G)$, yielding a constant competitive ratio for Blocking.
On general graphs, however, this separation property alone is known to not guarantee such a bound.

To obtain a constant competitive ratio on general graphs, we introduce a stronger separation property that also rules out short paths of lighter edges between distinct discovery edges of the same weight.
In \cref{sec:discovery_edges}, we show that two types of discovery edges suffice to account for the algorithm's total cost up to a constant factor.
In \cref{sec:separated_families}, we formalize the stronger separation property and show that these edges are covered by three families satisfying it.
Finally, in \cref{sec:lighntess_of_separated_families}, we prove that every such family has total weight $\bigO(\opt(G))$ for every graph $G$, yielding the desired competitive ratio.
This lightness result for families satisfying the separation property is purely graph-theoretic: its statement and proof are independent of both the remainder of the paper and the graph exploration problem, so the result may also be of independent interest.

This stronger separation property guides the design of our algorithm, which we present in \cref{sec:algorithm}.
We retain the blocking condition from previous work, so every blocked boundary edge, which we call a dominated boundary edge, is ineligible for traversal.
The main new ingredient of our algorithm is the way we organize the explored part of the graph to determine which undominated boundary edges are eligible for traversal.
For each weight $W$, we group nearby visited vertices into \emph{clusters} of diameter $\bigO(W)$.
Whenever we traverse a boundary edge of weight $W$ whose visited endpoint lies outside all clusters for that weight, we create a new cluster around that endpoint.
This property, together with the blocking condition, then allows us to deduce the separation property for the discovery edges that caused the creation of a cluster.

Several discovery edges of weight $W$ may leave the same vertex, so we cannot expect their departure vertices to be separated.
We therefore look for separation at the newly visited endpoints.
We organize the clusters for each weight $W$ into paths, with each cluster at an endpoint of a path keeping track of at most one discovery edge of weight $W$.
Each discovery edge is tracked immediately after its traversal, so we allow traversals of weight-$W$ boundary edges only from endpoint clusters and from vertices which do not belong to any cluster at scale $W$.
When edges recorded on different paths reach nearby vertices, we join the paths at the corresponding clusters.
This ensures that, at every time, a recorded discovery edge can be close to only one other such edge (at the other endpoint of the cluster-path), which allows us to prove the separation property for the remaining discovery edges.
The path order also plays a role in the correctness proof.
When a cluster loses its last weight-$W$ boundary edge, we delete it, which may turn its neighbors on the path into endpoints.
Since the paths were joined at nearby clusters, the agent is still close enough to reach any boundary edge that becomes eligible through this deletion.

\section{Algorithm}\label{sec:algorithm}

In this section, we describe our algorithm that achieves a constant competitive ratio.
Throughout, let $G$ denote the input graph. Recall that we assume all edge weights in $G$ to be powers of two.

\subsection{Eligible boundary edges}

A key ingredient of our algorithm is the way we organize the explored part of the graph.
We first introduce the definitions needed to describe how the agent chooses the next boundary edge for traversal and defer the routine for maintaining this organization to the next subsection.

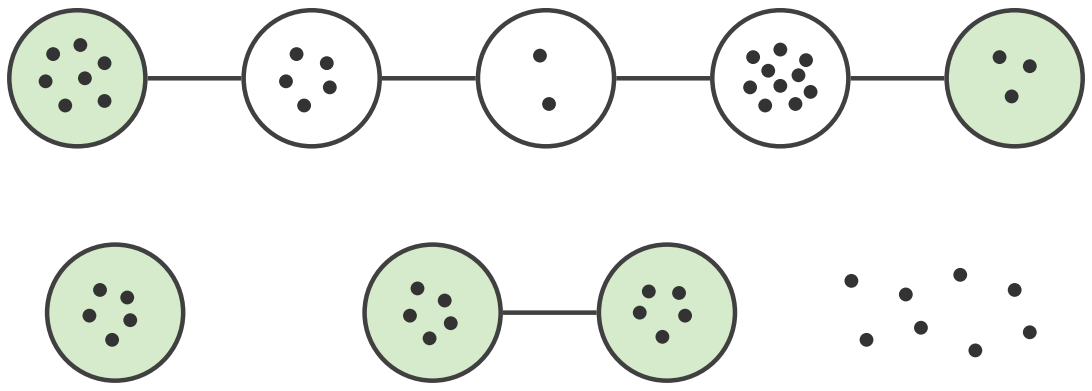
\begin{figure}
  \centering
  \begingroup
  \definecolor{cpEndpoint}{HTML}{D5EBCB}

  \begin{tikzpicture}[
      cluster/.style={
        circle, draw=black!75, line width=.85pt,
        minimum size=9mm, inner sep=0pt, fill=white
      },
      endpoint/.style={cluster, fill=cpEndpoint},
      adjacency/.style={draw=black!75, line width=.85pt},
      dot/.style={fill=black!80}
    ]

    \def\edgelen{1.55}

    \node[endpoint] (v1) at (0,0) {};
    \node[cluster]  (v2) at (\edgelen,0) {};
    \node[cluster]  (v3) at (2*\edgelen,0) {};
    \node[cluster]  (v4) at (3*\edgelen,0) {};
    \node[endpoint] (v5) at (4*\edgelen,0) {};

    \foreach \a/\b in {v1/v2,v2/v3,v3/v4,v4/v5}
      \draw[adjacency] (\a) -- (\b);

    \foreach \x/\y in {
      -.16/.16,.02/.22,.18/.10,-.21/-.02,
      .05/.00,-.08/-.18,.18/-.15
    }
      \fill[dot] ($(v1.center)+(\x,\y)$) circle (1.3pt);

    \foreach \x/\y in {
      -.10/.16,.10/.10,-.17/-.02,.12/-.06,-.05/-.18
    }
      \fill[dot] ($(v2.center)+(\x,\y)$) circle (1.3pt);

    \foreach \x/\y in {-.04/.15,.02/-.17}
      \fill[dot] ($(v3.center)+(\x,\y)$) circle (1.3pt);

    \foreach \x/\y in {
      -.18/.14,.00/.19,.17/.12,-.08/.05,.12/.02,
      -.20/-.06,.00/-.05,.20/-.09,-.10/-.18,.10/-.17
    }
      \fill[dot] ($(v4.center)+(\x,\y)$) circle (1.3pt);

    \foreach \x/\y in {-.10/.14,.10/.08,-.02/-.12}
      \fill[dot] ($(v5.center)+(\x,\y)$) circle (1.3pt);

    \node[endpoint] (m)  at (.25,-1.55) {};
    \node[endpoint] (b1) at (2.35,-1.55) {};
    \node[endpoint] (b2) at (3.90,-1.55) {};
    \draw[adjacency] (b1) -- (b2);

    \foreach \x/\y in {
      -.10/.15,.08/.10,-.17/-.02,.10/-.05,-.02/-.18
    }
      \fill[dot] ($(m.center)+(\x,\y)$) circle (1.3pt);

    \foreach \x/\y in {
      -.10/.16,.08/.08,-.15/-.02,.12/-.07,-.02/-.17
    }
      \fill[dot] ($(b1.center)+(\x,\y)$) circle (1.3pt);

    \foreach \x/\y in {
      -.12/.14,.08/.13,-.18/.00,.12/-.02,-.03/-.16
    }
      \fill[dot] ($(b2.center)+(\x,\y)$) circle (1.3pt);

    \foreach \x/\y in {
      5.12/-1.34,5.48/-1.43,5.84/-1.30,6.20/-1.40,
      5.22/-1.73,5.58/-1.65,5.94/-1.80,6.30/-1.68
    }
      \fill[dot] (\x,\y) circle (1.3pt);

  \end{tikzpicture}
  \endgroup

  \caption{Clusters at a fixed scale $W$. Circles represent clusters,
    dots represent explored vertices, and lines show cluster-path adjacency;
    graph edges are omitted. Endpoint clusters are marked green. Dots outside circles are vertices not contained in any cluster. Boundary edges
    of weight~$W$ whose explored endpoint lies in a cluster that is not an endpoint-cluster are not eligible for traversal.}
  \label{fig:cluster-path}
\end{figure}

For every $W\in 2^{\Z}$, which we refer to as a \emph{scale}, we maintain a family of pairwise disjoint sets of explored vertices, called \emph{clusters}.
Once a cluster~$C$ is created, its vertex set remains fixed.
At each scale, we organize the clusters into paths, which we call \emph{cluster paths} to distinguish them from paths in~$G$.
We call their endpoints \emph{endpoint clusters}, including clusters that form singleton paths (cf.~\cref{fig:cluster-path}). 
While a cluster $C$ at scale $W$ is an endpoint cluster, it can keep track of at most one discovery edge~$e$ of weight $W$ with $x_e\in C$, called its \emph{reference edge}.
The reference may later be updated to another discovery edge or cleared.
After a vertex is visited for the first time, we may create a new cluster, reorganize the paths, and set, update, or clear the clusters' reference edges.

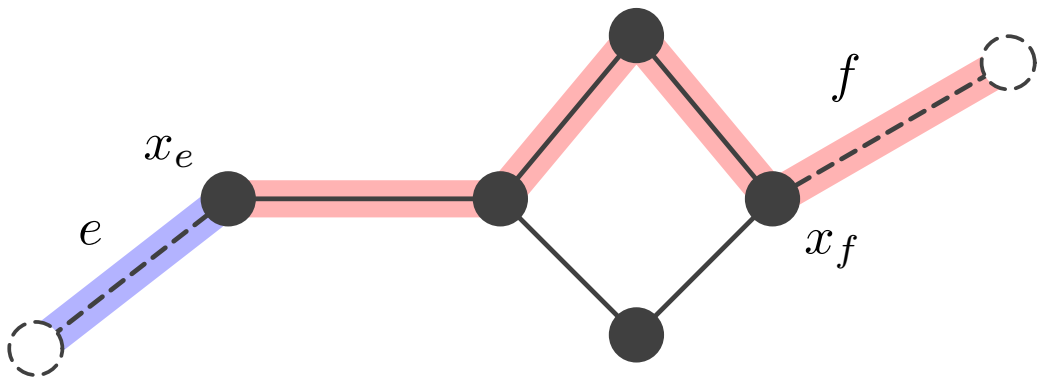
\begin{figure}
  \centering
  \begin{tikzpicture}[
      x=.9cm, y=.9cm, font=\small,
      line cap=round, line join=round,
      edge/.style={draw=black!75, line width=.9pt},
      boundary/.style={edge, dash pattern=on 3pt off 2pt},
      visited/.style={
        circle, fill=black!75, draw=black!75,
        minimum size=10pt, inner sep=0pt
      },
      unvisited/.style={
        circle, fill=white, draw=black!75,
        densely dashed, line width=.7pt,
        minimum size=10pt, inner sep=0pt
      },
      highlight/.style={line width=7pt, opacity=.3}
    ]

    \coordinate (xe) at (0,0);
    \coordinate (b)  at (2,0);
    \coordinate (c)  at (3,1.2);
    \coordinate (xf) at (4,0);
    \coordinate (r)  at (3,-1);
    \coordinate (ye) at ({-sqrt(2)},-1.1);
    \coordinate (yf) at ({4+sqrt(3)},1);

    \draw[highlight, blue] (xe) -- (ye);
    \draw[highlight, red]
      (xe) -- (b) -- (c) -- (xf) -- (yf);

    \draw[edge] (xe) -- (b) -- (c) -- (xf);
    \draw[edge] (b) -- (r) -- (xf);

    \draw[boundary]
      (xe) -- node[above left=2pt] {$e$} (ye);

    \draw[boundary]
      (xf) -- node[above left=2pt] {$f$} (yf);

    \foreach \v in {xe,b,c,xf,r}
      \node[visited] at (\v) {};

    \foreach \v in {ye,yf}
      \node[unvisited] at (\v) {};

    \node[above left=3pt]  at (xe) {$x_e$};
    \node[below right=3pt] at (xf) {$x_f$};

  \end{tikzpicture}

  \caption{The boundary edge $e$ (blue) is $\delta$-dominated by $f$
    if $w(f)<w(e)$ and $d(x_e,x_f)+w(f)\leq\delta w(e)$.
    The red route follows a shortest explored path from $x_e$ to $x_f$
    and then $f$. Filled vertices are visited; hollow dashed vertices
    are unvisited.}
  \label{fig:delta-blocked}
\end{figure}

Next, for $\delta\geq 1$, a boundary edge $e$ is called \emph{$\delta$-dominated} (cf.~\cref{fig:delta-blocked}) if there is another boundary edge $f$ with $w(f)<w(e)$ and
\begin{equation}\label{eq:blocking}
    d(x_e,x_f)+w(f)\leq \delta \cdot w(e).
\end{equation}

Previous work refers to such boundary edges as \emph{blocked}~\cite{Kalyanasundaram94,Megow2012,BaligacsDHS26}.
We use the term \emph{dominated} to emphasize that, in our algorithm, even an undominated boundary edge may be ineligible for traversal.

With clusters maintained by the subroutine $\organize_{\alpha}$ parameterized by $\alpha\geq 1$, we say that a boundary edge $e$ is \emph{$\alpha$-$\delta$-eligible} if
\begin{itemize}
    \item $e$ is not $\delta$-dominated; and
    \item at scale $w(e)$, $x_e$ belongs to an endpoint cluster or to no cluster.
\end{itemize}
The resulting algorithm $\traverse_{\alpha, \delta}$ is formally given in \cref{alg:traverse}.
The algorithm is parameterized by $\alpha, \delta\geq 1$, and takes as input a vertex $z$ denoting the agent's current position.
Throughout the paper, we treat $\alpha$ and $\delta$ as fixed but arbitrary constants and our proof establishes that, for a suitable choice of these parameters, our algorithm is constant-competitive.
Whenever there is an~$\alpha$-$\delta$-eligible boundary edge close enough to the current position $z$, the algorithm traverses it, then reorganizes the clusters by invoking the subroutine $\organize_{\alpha}$ and then recursively proceeds from the new position.
Initially, we call $\traverse_{\alpha,\delta}(s)$ for the starting position~$s$.

\begin{algorithm}[h]
\caption{$\traverse_{\alpha,\delta}(z)$}
\label{alg:traverse}
\DontPrintSemicolon
\While{there is an $\alpha$-$\delta$-eligible boundary edge $e$ with $d(z,x_e)\leq \delta\cdot w(e)$}{
    travel from $z$ to $x_e$ along a shortest path in $G[\visited]$, then traverse $e$ to $y_e$\;
    $\organize_{\alpha}(x_e,y_e,w(e))$\;
    $\traverse_{\alpha,\delta}(y_e)$\;
    travel back to $z$ along a shortest path in $G[\visited]$\;
}
\end{algorithm}

\subsection{Reorganization of clusters}

In this subsection, we define the subroutine $\organize_{\alpha}(x,y,W)$, formally defined in \cref{alg:organize}, which is invoked directly after an eligible boundary edge $\{x,y\}$ of weight $W$ has been traversed.

\begin{figure}[t]
  \centering
  \begingroup
  \definecolor{ccOld}{HTML}{4A90E2}
  \definecolor{ccNew}{HTML}{45B96B}
  \definecolor{ccGreen}{HTML}{277341}
  \definecolor{ccRed}{HTML}{B83240}

  \begin{tikzpicture}[
      font=\small, line cap=round, line join=round,
      vertex/.style={
        circle, draw=none, fill=black!75,
        minimum size=2.4mm, inner sep=0pt
      },
      unseen/.style={
        circle, densely dashed, draw=black!55, fill=white,
        line width=.55pt, minimum size=2.4mm, inner sep=0pt
      },
      edge/.style={draw=black!65, line width=.7pt},
      boundary/.style={
        edge, draw=black!55, dash pattern=on 3pt off 2pt
      },
      weight/.style={
        font=\footnotesize, fill=white, inner sep=1.2pt
      },
      fresh/.style={
        draw=ccRed, line width=1.2pt,
        -{Stealth[length=2mm,width=1.5mm]}
      }
    ]

    \begin{scope}
      \node[vertex] (pL) at (-1.7,1.3) {};
      \node[vertex] (qL) at (-1.7,0) {};

      \node[vertex,fill=ccOld] (aL) at (0,0) {};
      \node[vertex,fill=ccOld] (bL) at (0,1.3) {};

      \node[vertex] (uL) at (1.7,0) {};
      \node[vertex] (xL) at (0,-1.3) {};
      \node[vertex] (yL) at (1.7,-1.3) {};

      \node[unseen] (vL) at (1.7,1.3) {};
      \node[unseen] (wL) at (1.7,-2.4) {};

      \draw[edge]
        (pL) -- node[weight,left] {$10$} (qL);
      \draw[edge]
        (qL) -- node[weight,above] {$15$} (aL);
      \draw[edge]
        (aL) -- node[weight,left] {$1$} (bL);
      \draw[edge]
        (aL) -- node[weight,above] {$1$} (uL);
      \draw[edge]
        (aL) -- node[weight,left] {$1$} (xL);

      \draw[fresh]
        (xL) -- node[weight,above,text=ccRed] {$1$} (yL);

      \draw[boundary]
        (aL) -- node[weight,above] {$1$} (vL);
      \draw[boundary]
        (yL) -- node[weight,right] {$1$} (wL);
    \end{scope}

    \draw[
      -{Stealth[length=3mm,width=2mm]},
      line width=1pt,
      draw=black!60
    ]
      (2.35,-.55) -- (3.25,-.55);

    \begin{scope}[xshift=5.6cm]
      \node[vertex] (pR) at (-1.7,1.3) {};
      \node[vertex] (qR) at (-1.7,0) {};

      \node[vertex,fill=ccOld] (aR) at (0,0) {};
      \node[vertex,fill=ccOld] (bR) at (0,1.3) {};

      \node[vertex,fill=ccNew] (uR) at (1.7,0) {};
      \node[vertex,fill=ccNew] (xR) at (0,-1.3) {};
      \node[vertex,fill=ccNew] (yR) at (1.7,-1.3) {};

      \node[unseen] (vR) at (1.7,1.3) {};
      \node[unseen] (wR) at (1.7,-2.4) {};

      \draw[edge]
        (pR) -- node[weight,left] {$10$} (qR);
      \draw[edge]
        (qR) -- node[weight,above] {$15$} (aR);
      \draw[edge]
        (aR) -- node[weight,left] {$1$} (bR);
      \draw[edge]
        (aR) -- node[weight,above] {$1$} (uR);
      \draw[edge]
        (aR) -- node[weight,left] {$1$} (xR);

      \draw[fresh]
        (xR) -- node[weight,above,text=ccRed] {$1$} (yR);

      \draw[boundary]
        (aR) -- node[weight,above] {$1$} (vR);
      \draw[boundary]
        (yR) -- node[weight,right] {$1$} (wR);

      \node[
        circle, draw=ccGreen, fill=none,
        line width=.8pt, minimum size=4.8mm, inner sep=0pt
      ] at (xR.center) {};
    \end{scope}

  \end{tikzpicture}
  \endgroup

  \caption{Cluster creation for $W=1$, $\alpha=4$.
    Left and right represent the clusters before and after cluster creation respectively.
    Blue vertices form the existing cluster, while green
    vertices form the new cluster, centered at the circled vertex.
    Dashed vertices and edges are unexplored vertices and boundary edges.
    The black vertices are unclustered. The red edge is the boundary edge whose traversal triggered the creation of the cluster.}
  \label{fig:cluster-creation}
\end{figure}
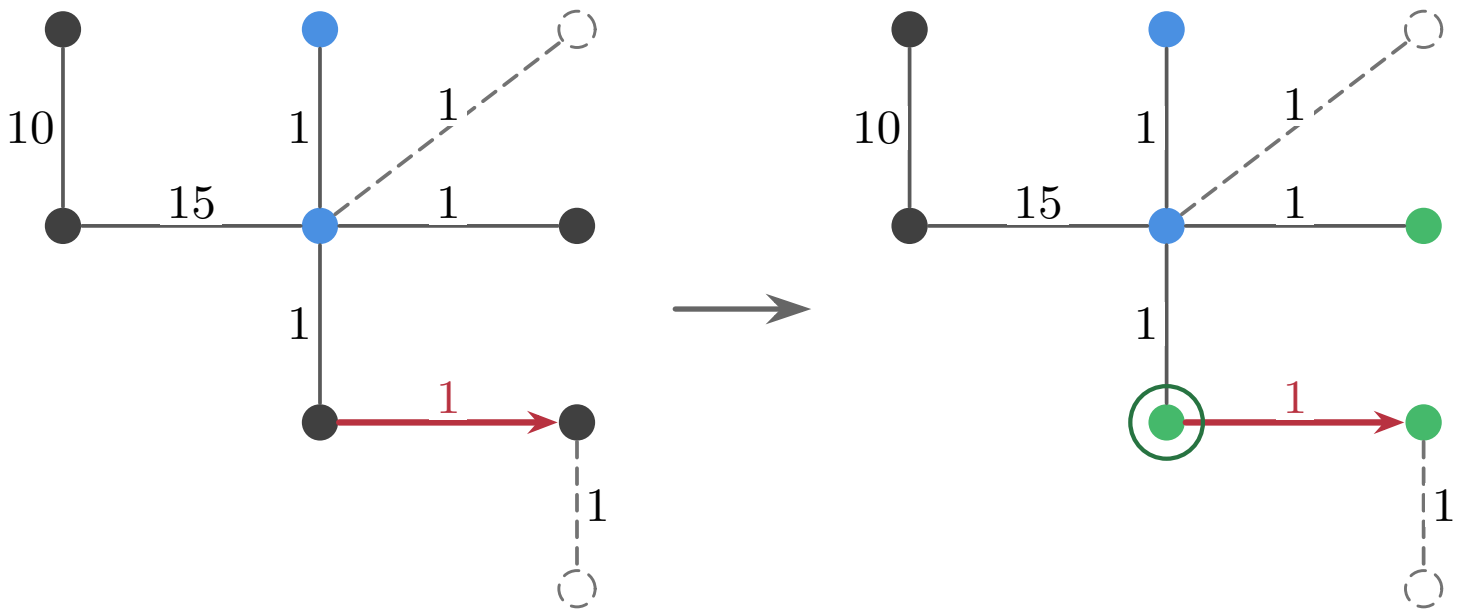

First, if~$x$ does not yet belong to a cluster at this scale, the algorithm creates one consisting of~$x$ and all other explored vertices within distance $\alpha W$ of $x$ that do not yet belong to a scale-$W$ cluster (see \cref{fig:cluster-creation} for an example).
Thus, when the cluster is created, its diameter is at most~$2\alpha W$.
This bound continues to hold because its vertex set remains fixed and distances between explored vertices never increase.

Clusters at each scale are disjoint by construction. Any newly created cluster initially forms a singleton cluster path, and is therefore an endpoint cluster. If $x$ already belonged to a scale-$W$ cluster before, then this is also an endpoint cluster by the fact that the just traversed edge $\{x,y\}$ was an eligible boundary edge.

The algorithm then sets the reference edge of the scale-$W$ cluster containing $x$ to the just traversed edge $\{x,y\}$. This maintains that only endpoint clusters have a reference edge and that reference edges of scale-$W$ clusters have weight~$W$.

Next, the algorithm reorganizes the cluster paths at each scale~$W'$.
It first deletes any cluster in which no vertex is incident to a boundary edge of weight~$W'$.
Such a deletion may split a path in two.
Then, while there are clusters $C$ and $D$ on distinct cluster paths  whose reference edges are sufficiently close to each other (in particular they are endpoint clusters because they have a reference edge), the algorithm joins their paths together at $C$ and $D$.
We call this a \emph{join operation} and clear the references of both clusters as part of the operation to maintain that only endpoint clusters can have a reference edge.

For later use, we record the property established above.
\begin{observation}\label{obs:cluster_properties}
    For every $u,v$ in the same cluster at scale $W$, we have $d(u,v)\leq 2\cdot \alpha \, W$.
\end{observation}

\begin{algorithm}[h]
\caption{$\organize_{\alpha}(x,y,W)$}\label{alg:organize}
\DontPrintSemicolon
\If{$x$ belongs to no scale-$W$ cluster}{
    create a new cluster
    $\{u \in \visited :  u  \text{ is not contained in any scale-$W$ cluster}; d(x,u)\leq \alpha \, W\}$\;
    make this cluster a singleton cluster-path\;
}
set the reference edge of the scale-$W$ cluster containing $x$ to $\{x,y\}$\;
\ForEach{scale $W'$ with at least one cluster}{
    delete every scale-$W'$ cluster with no vertex incident to a boundary edge of weight $W'$\;
\While{two scale-$W'$ clusters on different paths have reference edges $e$ and $f$ with~$d(y_e,y_f)<\alpha W'$}{
    clear the references to $e$ and $f$ in their respective clusters $C$ and $D$\;
    join the two cluster paths at $C$ and $D$\;
}
}
\end{algorithm}

\subsection{Correctness of the algorithm}

We first establish the correctness of our algorithm under a suitable choice of parameters.
For this, we first establish in the following lemma that, if a boundary edge turns from ineligible to eligible, then the agent is nearby.

\begin{lemma}\label{lem:eligible_closeness}
Assume $5\alpha +3\leq \delta$. If a boundary edge $e$ of weight~$W$ is eligible after a discovery at~$z$ (i.e., when $z$ is visited for the first time) but was not an eligible boundary edge before it, then~$d(z,x_e)\leq \delta W$.    
\end{lemma}

\begin{proof}
First, observe that, for every scale $W\in 2^{\Z}$, any two vertices contained in adjacent clusters in a cluster-path have distance at most $(5\alpha+2)W$ in $G[\visited]$.
Indeed, consider the moment when two clusters~$C,D$ become adjacent through a join operation, and let $e,f$ be their reference edges immediately before the join.
For any $u\in C$ and $v\in D$, \cref{obs:cluster_properties} and the joining condition give
\[
d(u,v)
\leq d(u,x_e)+w(e)+d(y_e,y_f)+w(f)+d(x_f,v)
< (2\alpha+1+\alpha+1+2\alpha)W
=(5\alpha +2)W.
\]
This bound remains valid afterwards because cluster memberships are fixed and distances cannot increase.

Now let $e$ be an edge of weight~$W$ becoming eligible upon discovery of $z$.
If $e$ only becomes a boundary edge during this discovery, then $x_e=z$ is newly visited and $d(z,x_e)=0$, completing the proof.
Otherwise, we distinguish two cases: $e$ was previously dominated, or it was not dominated but the cluster containing $x_e$ was not an endpoint cluster.

In the first case, let $f$ be a boundary edge that dominated $e$ before the discovery of $z$. Then $y_f=z$ and
the domination condition~\eqref{eq:blocking}, applied before the discovery, gives
\[
d(z,x_e)
= d(y_f, x_e)
\leq w(f)+d(x_f,x_e)
\overset{\eqref{eq:blocking}}{\leq} \delta W.
\]
In the second case, let $C$ be the cluster containing $x_e$.
Note that $C$ can become an endpoint cluster only through the deletion of an adjacent cluster $D$.
Immediately before the discovery of~$z$, $D$ has an incident boundary edge $f$ of weight~$W$ with $x_f\in D$.
Then we have $y_f=z$ and, as established above, since $x_f$ and $x_e$ are in adjacent clusters, we have $d(x_f,x_e)\leq (5\alpha+2) W$.
Together with~$5\alpha +3 \leq \delta$, this yields
\[
d(z,x_e)
= d(y_f, x_e)
\leq w(f)+d(x_f,x_e)
\leq W+ (5\alpha +2) W
\leq \delta W.
\]
Hence, in either case, we have $d(z, x_e)\leq \delta W$.
\end{proof}

With this, we can now prove correctness of the algorithm.

\begin{lemma}\label{lem:correctntess}

If $5\alpha +3\leq \delta$, the algorithm $\traverse_{\alpha, \delta}(s)$ is correct, i.e., it terminates, visits every vertex, and returns to the starting position~$s$.

\end{lemma}

\begin{proof}
It is immediate that the algorithm terminates and the agent returns to $s$.
It only remains to prove that all vertices are explored.
Assume for the sake of contradiction that there are unvisited vertices left.
Then, upon termination, there are boundary edges left, and let $W$ be the lightest weight of such a boundary edge. 
Note that weight $W$ boundary edges are not dominated upon termination. 
If there are no clusters at scale~$W$ upon termination, choose any boundary edge $e$ of weight~$W$, which is eligible since $x_e$ belongs to no cluster at that scale.
Otherwise, choose an endpoint cluster at scale~$W$ and an incident boundary edge $e$ of weight~$W$, which exists by the deletion rule and is eligible since $x_e$ belongs to an endpoint cluster. 
Consider the last point in time it turned eligible, say, upon visiting vertex $z$ for the first time.
By \cref{lem:eligible_closeness}, we have $d(z, x_e)\leq \delta W$, so that $e$ is selected during the execution of $\traverse_{\alpha,\delta}(z)$, giving a contradiction.
\end{proof}

\section{Analysis}\label{sec:analysis}

Throughout this section, we fix an input graph~$G$ whose edge weights lie in $2^{\Z}$ and consider an arbitrary run of the algorithm on~$G$.

\subsection{Bounding the algorithm's cost in terms of discovery edges}\label{sec:discovery_edges}

Our goal is to bound the algorithm's cost in terms of the total weight of two types of discovery edges.
As a first step, we bound the cost in terms of $w(P)$, where $P$ denotes the set of all discovery edges in the fixed run.

\begin{observation}\label{lem:cluster-walk}
The total traveled distance is at most $(2\delta +2)\cdot w(P)$.
\end{observation}

\begin{proof}
Cost is only incurred during execution of lines 2 and 5 of \cref{alg:traverse}.
If~$e$ is the edge chosen in the while-loop, then $e$ becomes a discovery edge upon the traversal in line 2. The cost incurred in line~2 is at most $(\delta+1) w(e)$, and, in line~5, the agent can simply backtrack the path chosen in line~2, incurring at most the same cost.
Therefore, the total cost is at most~$\sum_{e\in P} 2\cdot (\delta+1) \cdot w(e)= (2\delta +2)\cdot w(P)$.
\end{proof}

By the previous observation, it suffices to bound the total weight of the discovery edges.
We next establish that it suffices to bound the total weights of two special types of discovery edges.
For this, the \emph{initial edge} of a cluster is the discovery edge whose traversal creates that cluster, and we let $I$ denote the set of all initial edges (over all scales).
A discovery edge is \emph{replaced} if line~4 of \cref{alg:organize} updates a cluster's reference from that edge to another discovery edge.
We denote the set of replaced edges by $R$.
Note that an edge may belong to both $I$ and $R$.

\begin{lemma}\label{lem:cluster-assignments}
We have $w(P)\leq w(R)+ 5 \cdot w(I)$.
\end{lemma}

\begin{proof}
Fix a scale $W$. Every discovery edge $e$ of weight $W$ becomes the reference edge of a scale-$W$ cluster at some time.
Upon termination, no clusters remain, so one of the following three cases occurs:
(1) $e$ is replaced, i.e., $e\in R$; (2) the reference to $e$ is cleared without replacement; (3) the cluster of $e$ is deleted while $e$ is still a reference edge.

In case (1), we simply bound the contribution of $e$ to $w(P)$ by its contribution to $w(R)$.
It only remains to bound the contribution of edges $e$ falling into cases (2) and (3) by $5 w(I)$.
For this, let $k$ denote the total number of created clusters at scale $W$. 
Then, the total number of cluster deletions is also $k$, and the total number of join operations is at most $2k$ because the creation or deletion of a cluster increases the number of cluster-paths by at most one, while the join operation decreases the number of cluster-paths by one. 
During a join operation, at most two references are cleared, so references to at most $4k$ edges are cleared without replacement.
To summarize, edges of weight $W$ falling into cases (2) or (3) contribute at most $5kW$ to $w(P)$, while the contribution of discovery edges of weight $W$ to $w(I)$ is $kW$.

Summing over all scales completes the proof of the lemma.
\end{proof}

\subsection{Separated families}\label{sec:separated_families}
\newcommand{\designated}{\mathrm{end}}

We have shown so far that it suffices to bound the total weight of the initial edges and of the replaced edges.
We next establish a structural property of these sets, stated in terms of the following definition.

\begin{definition}
\label{def:separated_family}
Consider an undirected graph in which all edge weights are powers of two and let~$\gamma\geq 1$.
    A \emph{$\gamma$-separated family} is a subset of edges $F$ together with designated endpoints $\designated(e)\in e$ for each $e\in F$ such that, for any $W\in 2^{\Z}$, there is no path of length less than $\gamma\cdot W$, containing only edges of weight strictly less than $W$, and connecting two vertices $u$ and $v$ fulfilling one of the following two conditions:
    \begin{enumerate}[label=\roman*)]
        \item\label{it:separated_condition_cycle} $\{u,v\}\in F$ with $w(\{u,v\})=W$,
        \item $u=\designated(e), v=\designated(f)$ for distinct $e,f\in F$ with $w(e)=w(f)=W$.
    \end{enumerate}
\end{definition}

The following lemma gives the separation properties we need for the initial and replaced edges.

\begin{lemma}\label{lem:cluster-separation} If $3\alpha+1<\delta$, the following claims are true:
\begin{enumerate}[label=\alph*)]
    \item The initial edges with $\designated(e)=x_e$ form an $\alpha$-separated family.
    \item The replaced edges with $\designated(e)=y_e$ can be partitioned into two $\alpha$-separated families.
\end{enumerate}
\end{lemma}

\begin{proof}
Fix a scale $W$.
For this proof, we call a path of length less than $\alpha W$ that only contains edges of weight less than $W$ a \emph{$W$-light path}.
Consider a discovery edge $e$ of weight $W$. Just before it is traversed, observe that every $W$-light path beginning in $x_e$ is fully explored. Indeed, otherwise, $e$ would be dominated, preventing the agent from traversing it.
Therefore, even the set of all discovery edges does not admit paths as in \cref{it:separated_condition_cycle} of \cref{def:separated_family}.
It remains to verify the condition on paths between distinct designated endpoints.

For part a) of the lemma, suppose for a contradiction that $e$ and $f$ are distinct initial edges of weight $W$ and that a $W$-light path joins $x_e$ and $x_f$.
Assume that $e$ is traversed first.
By the observation above, the entire path has already been explored when $e$ is traversed.
Thus, when the cluster centered at $x_e$ is created, $x_f$ either belongs to an existing scale-$W$ cluster or is included in the new one.
The cluster containing $x_f$ cannot be deleted until $f$ is traversed as, during this time,~$f$ is a boundary edge.
Hence traversing $f$ does not create a cluster, contradicting that $f$ is initial. 

For part b), we consider the replaced edges in reverse order of replacement and add each to one of two sets of discovery edges maintaining that each set is an $\alpha$-separated family.
We show an even stronger property: for each replaced edge $e$ of weight $W$, there is at most one edge $f$ of weight $W$ replaced later such that there is a $W$-light path joining $y_e$ and $y_f$.
Note that the property implies the lemma.

To prove the property, fix a replaced edge $e$ of weight $W$ and let $e'$ be the edge that replaces it.
We first show that, just before $e'$ is traversed, every $W$-light path starting at $y_e$ is fully explored.
Since $e'$ replaces $e$, the vertices $x_{e'}$ and $x_e$ belong to the same scale-$W$ cluster, so $d(x_{e'},x_e)\le 2\alpha W$ by \cref{obs:cluster_properties}.
Suppose that some $W$-light path starting at $y_e$ is not fully explored, and let~$h$ be its first boundary edge.
The prefix up to and including $h$ gives $d(y_e,x_h)+w(h)<\alpha W$, and hence
\[
    d(x_{e'},x_h)+w(h)
    \le d(x_{e'},x_e)+w(e)+d(y_e,x_h)+w(h)
    < 2\alpha W+W+\alpha W
    = (3\alpha+1)W
    < \delta W.
\]
Since $w(h)<W$, the edge $h$ would dominate $e'$, a contradiction.
Therefore, indeed every $W$-light path beginning in $y_e$ is fully explored at the moment before replacement.

Now suppose that a $W$-light path joins $y_e$ to $y_f$ for some edge $f$ of weight $W$ replaced later than~$e$.
By the previous paragraph, then $y_f$ has already been visited at the time when $e$ is replaced.
In particular, since $f$ is the discovery edge of $y_f$, $f$ has already been traversed at that time.
As $f$ is replaced later than $e$, both edges are still the reference edges of their respective clusters immediately before $e$ is replaced.
The explored path gives $d(y_e,y_f)<\alpha W$.
If the two clusters were on different cluster paths, they would therefore still satisfy the condition for joining their paths, contradicting that the last cluster update has finished.
Thus $e$ and $f$ are reference edges of clusters of the same path.
One endpoint cluster already has $e$ as its reference edge, and the other can have at most one reference edge.
Hence there is at most one such $f$.

This describes a partition in every scale and unioning across different scales gives the desired partition.
\end{proof}

\subsection{Lightness of separated families}\label{sec:lighntess_of_separated_families}

So far, we have bounded the cost of our algorithm by a constant multiple of the combined weight of three $\alpha$-separated families of edges.
We now turn to the graph-theoretic ingredient of our analysis showing that such families are light.
This part of our analysis is independent of the preceding steps.
Throughout this subsection, let $G$ be a graph whose edge weights are positive powers of two, and let $\mst$ denote a minimum spanning tree of it.

\begin{theorem}\label{thm:separated_family_lightness}
If \(\gamma\ge 64\) and \(F\) is a \(\gamma\)-separated family of edges of $G$, then
$
  w(F)\le8w(\mathrm{MST}).
$
\end{theorem}

We prove the theorem in several steps, beginning with a simple observation that bounds the number of pairwise distant vertices in a tree in terms of its total weight.

\begin{observation}\label{obs:packing}
Let \(T\) be a tree with nonnegative edge weights with a distinguished set of vertices that we call \emph{marked}.
If $w(T)\geq D>0$ and the marked vertices have pairwise distance at least
\(D\), then the number of marked vertices is at most \(\frac{2w(T)}{D}\).
\end{observation}

\begin{proof}
For zero or one marked vertex the claim is trivial. Otherwise, consider a depth-first-search traversal of $T$. It traverses every edge twice, so its total length is $2w(T)$. Let $v_1,\ldots,v_k$ denote the marked vertices ordered by the time they are first visited by the traversal. Then, by the triangle inequality, we obtain
$2w(T)\geq \sum_{i=1}^{k-1} d(v_i,v_{i+1}) + d(v_k, v_1) \geq kD$, which implies the assertion.
\end{proof}

\begin{lemma}[Forest selection]\label{lem:forestselection}
Consider a graph with $m$ edges, where we allow parallel edges but no self-loops.
Assume the edges can be directed such that every vertex has in-degree at most one.
Then we can select a set of at least $\frac{m}{2}$ edges that form a forest (without parallel edges).
\end{lemma}

\begin{proof}
Let $H_1,\ldots,H_k$ be the connected components of the (undirected) graph that contain at least one edge, and write $n_i \coloneqq |V(H_i)|$ and $m_i \coloneqq |E(H_i)|$.
Since, in the directed graph, every vertex has in-degree at most 1, we have $m_i \le n_i$. Since $H_i$ contains at least one edge, we have $n_i\geq 2$, so $n_i-1\geq \frac{n_i}{2}\geq \frac{m_i}{2}$.

For each $i$, we choose a spanning tree $T_i$ of $H_i$ without parallel edges. Then the union of the $T_i$ is a forest and the number of selected edges is $\sum_{i=1}^k (n_i-1)\geq \sum_{i=1}^k \frac{m_i}{2}=\frac{m}{2}$ as required.
\end{proof}

For every edge $e$ and every integer $i$, let
\[
  w_i(e)=
  \begin{cases}
    w(e),&w(e)<2^i,\\
    2w(e),&w(e)\ge2^i.
  \end{cases}
\]
As with $w$, we write $w_i(T)=\sum_{e\in E(T)}w_i(e)$ for any subgraph $T$ of $G$.

In our proof of \cref{thm:separated_family_lightness}, we will start with a minimum spanning tree and repeatedly replace parts of it with edges from $F$, using the following lemma.

\begin{lemma}[Tree exchange]\label{lem:exchange}
Let $\gamma\geq 64$ and $i \in \Z$, let \(h\) be the number of edges in a $\gamma$-separated family~$F$ of weight \(W=2^i\). Let $Z$ be a set of vertices containing
both endpoints of every such edge (and possibly containing additional vertices).
Then, for every tree \(T\) in \(G\) with \(Z\subseteq V(T)\), there
is a tree~\(T'\) in \(G\) with \(Z\subseteq V(T')\) such that
\begin{equation*}
  w_i(T)-w_{i+1}(T')
  \ge \frac{Wh}{2}-\frac{W |Z|}{16}.
\end{equation*}

\end{lemma}

\begin{proof}
If the right-hand side of the inequality is not positive, we can take \(T'=T\). From now on we can assume $h\geq 1$, so \(|Z|\ge2\).

We modify $T$ in several steps.
First, repeatedly remove leaves outside $Z$ until we are left with a tree having only leaves in $Z$.
Then repeatedly remove a vertex outside $Z$ of degree two, replacing its two incident edges by a single auxiliary edge joining its neighbors.
Let $H$ be the resulting tree, where each edge represents a path in $T$ and has weight equal to the sum of $w_i(e)$ over the edges $e$ of that path.
Since every vertex in $Z$ has degree at least one and every vertex outside $Z$ has degree at least three, the degree sum formula gives
\(
    2(|V(H)|-1)\geq |Z|+3(|V(H)|-|Z|).
\)
Rearranging yields $|V(H)|\leq 2|Z|-2$.

Remove all edges of $H$ of weight at least $2W$ and consider the resulting components.
Since $H$ has fewer than $2|Z|$ edges, the remaining edges have total weight less than $4W|Z|$.
Each remaining edge represents a path consisting only of edges of $T$ of $w_i$-weight lighter than $2W$, and hence lighter than $W$, on which $w_i$ agrees with $w$.
Thus, within each component, distinct designated endpoints of weight-$W$ edges in $F$ have distance at least $\gamma W$.
Applying \cref{obs:packing} separately to each component of total weight at least $\gamma W$ and summing the resulting bounds, we find that these components together contain at most
\[
    \frac{2\cdot 4W|Z|}{\gamma W}
    =\frac{8|Z|}{\gamma}
    \leq\frac{|Z|}{8}
\]
of these designated endpoints.

Consequently, at least $h-|Z|/8$ designated endpoints lie in components of total weight less than $\gamma W$.
By $\gamma$-separation, each such component contains at most one of these endpoints, and the corresponding edge of $F$ has its other endpoint in a different component.
Form a multigraph whose vertices are the components and whose edges are these corresponding edges of $F$.
Direct each edge toward the component containing its designated endpoint.
This graph has no self-loops and every vertex has in-degree at most one, so \cref{lem:forestselection} gives a forest with $k\geq h/2-|Z|/16$ edges.

Extend this forest to a tree on all components by adding edges previously removed from $H$ whenever they do not create a cycle.
Exactly $k$ of the removed edges are then omitted.
Together with the edges inside the components, this gives a tree in which we replace each retained edge of~$H$ by its corresponding path in $T$ to obtain a tree $T'$ in $G$ containing $Z$.
Each omitted edge of~$H$ represents a path of total $w_i$-weight at least $2W$, whereas each inserted edge of $F$ has $w_{i+1}$-weight~$W$.
Since changing from $w_i$ to $w_{i+1}$ does not increase the weight of any retained edge of $T$, we obtain
\[
    w_i(T)-w_{i+1}(T')
    \geq k(2W-W)
    \geq \frac{Wh}{2}-\frac{W|Z|}{16}.\qedhere
\]
\end{proof}

We now have all the ingredients in place to prove the main result of this subsection, i.e., the lightness of separated families.

\begin{proof}[Proof of \cref{thm:separated_family_lightness}]
If \(F\) is empty, the theorem is trivial. Hence, assume that $F$ is non-empty.
Let~\(a,b\) be the smallest and largest exponents appearing in
the weights of \(F\). For \(a\le i\le b+1\), let $h_i$ be the number of edges of weight $2^i$ in $F$, and let $Z_i$ be the set of endpoints of edges in $F$ of weight at least $2^i$.

Let $T_a$ be an MST. 
For each $i=a,\ldots,b$, in this order, construct $T_{i+1}$ from $T_i$ by applying \cref{lem:exchange} with $(W,Z,T)=(2^i,Z_i,T_i)$.
Initially, \(Z_a\subseteq V(T_a)\), since \(T_a\) is spanning. At step \(i\), \cref{lem:exchange} gives \(Z_i\subseteq V(T_{i+1})\). Since \(Z_{i+1}\subseteq Z_i\), the next application is valid. From the lemma we get that
$$
w_a(T_a)-w_{b+1}(T_{b+1})=\sum_{i=a}^b w_i(T_i)-w_{i+1}(T_{i+1})\geq
\sum_{i=a}^b \frac{2^ih_i}{2}-\frac{2^i|Z_i|}{16}.
$$

We obtain
\begin{align*}
2w(\mathrm{MST})
&= 2w(T_a)\geq w_a(T_a)
\geq w_a(T_a)-w_{b+1}(T_{b+1})\\
&\geq \frac12\sum_{i=a}^b 2^ih_i-\frac1{16}\sum_{i=a}^b 2^i|Z_i|
=\frac{w(F)}2-\frac1{16}\sum_{i=a}^b 2^i|Z_i|\\
&\geq \frac{w(F)}2-\frac18\sum_{i=a}^b 2^i\sum_{j=i}^b h_j
=\frac{w(F)}2-\frac18\sum_{j=a}^b h_j\sum_{i=a}^j 2^i
\geq \frac{w(F)}2-\frac14\sum_{j=a}^b 2^jh_j\\
&=\frac{w(F)}4,
\end{align*}
which proves the theorem.
\end{proof}

We now summarize how the preceding bounds combine to prove our main result, i.e., that there exists a constant-competitive algorithm for online graph exploration.

\begin{proof}[Proof of \cref{thm:mainthm}]
For any constants $\alpha\geq 64$ and $\delta\geq 5\alpha+3$, the algorithm $\traverse_{\alpha,\delta}(s)$ is correct by \cref{lem:correctntess}.
Moreover, by \cref{lem:cluster-separation}, the initial edges form an $\alpha$-separated family and the replaced edges can be partitioned into two such families.
Writing $\mathrm{cost}$ for the total distance traveled by the algorithm on~$G$, we combine the preceding bounds to obtain
\begin{align*}
\mathrm{cost}&\leq (2\delta+2)\cdot w(P)&\textrm{\cref{lem:cluster-walk}}\\
&\leq (2\delta+2)\cdot (w(R)+5\cdot w(I))&\textrm{\cref{lem:cluster-assignments}}\\
&\leq (2\delta +2)\cdot 7\cdot 8\cdot w(\textrm{MST})&\textrm{\cref{lem:cluster-separation} and \cref{thm:separated_family_lightness}}\\
&\leq (2\delta+2)\cdot 56\cdot\opt.&\textrm{Equation \eqref{eq:opt-mst-bound}}
\end{align*}
Since $\delta$ is a constant and, as pointed out in the preliminaries, rounding up the edges weights to powers of two loses at most the multiplicative factor 2, we have completed the proof of the theorem.
\end{proof}

\paragraph*{AI methodology.}
We developed the result presented in this paper through iterative discussions with ChatGPT 6.2 Astra about how to adapt ideas from hDFS and \textsc{Blocking} to improve the competitive ratio.
A key idea we contributed was to organize the explored part of the graph, although the structure we initially proposed differed substantially from the one used in the final algorithm.
Following these discussions, we verified and significantly simplified the arguments and prepared the exposition.
We take full responsibility for the mathematical correctness of the arguments and the quality of the exposition.

\paragraph*{Acknowledgements.}

Júlia Baligács and Christian Coester are funded by the European Union (ERC, CCOO, 101165139). Views and opinions expressed are however those of the authors only and do not necessarily reflect those of the European Union or the European Research Council. Neither the European Union nor the granting authority can be held responsible for them.

Marek Zbysiński is funded by EPSRC grant EP/Z534870/1.

This work was supported in part by a grant of access to OpenAI models through the ChatGPT for Academic Researchers program.

\bibliographystyle{alphaurl}
\bibliography{ConstantCompetitiveGraphExploration}

\end{document}